\ifdefined\AddToHook\else
  \RequirePackage{fix-cm}
\fi
\documentclass[printer]{biometrika}

\usepackage{amsmath}
\ifdefined\AddToHook
  \usepackage{newtxtext}
  \usepackage[subscriptcorrection]{newtxmath}
\else
  \usepackage{times}
  \usepackage{amssymb}
\fi
\usepackage{bm}
\usepackage{booktabs,array,graphicx}
\usepackage[hidelinks]{hyperref}
\renewcommand{\printhistory}{}
\makeatletter
\providecommand{\paragraph}{%
  \@startsection{paragraph}{4}{\z@}{1.5ex \@plus .3ex \@minus .2ex}%
    {-1em}{\normalfont\normalsize\itshape}}
\makeatother
\setcitestyle{authoryear,round,semicolon,aysep={,},yysep={;}}

\newcommand{\R}{\mathbb{R}}
\newcommand{\Pcal}{\mathcal{P}}
\newcommand{\dd}{\,\mathrm{d}}
\newcommand{\ind}{\mathbf{1}}
\newcommand{\ald}{\operatorname{ALD}}
\newcommand{\normal}{\operatorname{N}}
\newcommand{\argmin}{\operatorname*{arg\,min}}
\newcommand{\E}{\mathbb{E}}
\newcommand{\Var}{\operatorname{Var}}

\title{Quantile Regression by Composition}
\author{Rong Jiang}
\affil{School of Statistics and Data Science, Shanghai University of International Business and Economics, China \email{jiangrong@suibe.edu.cn}}
\author{Jiangfeng Wang}
\affil{School of Statistics and Data Science, Zhejiang Gongshang University, China\\ Laboratory for Statistical Monitoring and Intelligent Governance of Common Prosperity, China \email{wjf2929@163.com}}
\author{\and Keming Yu*}
\affil{Department of Mathematical Sciences, Brunel University of London, UK \email{keming.yu@brunel.ac.uk}}

\begin{document}
\markboth{Rong Jiang, Jiangfeng Wang and Keming Yu}{Quantile Regression by Composition}
\maketitle
\thispagestyle{empty}

\begin{abstract}
Regression by composition (RBC), introduced by Farewell et al. (2026), provides a novel and flexible platform for developing statistical regression models through the composition of covariate-dependent transformations. Building on this framework, we introduce Quantile Regression by Composition (QRC), a flexible approach to conditional quantile modelling that provides a more direct and explicit representation of the target conditional quantile. Specifically, the proposed framework constructs a conditional response distribution by applying a sequence of covariate-dependent transformations to an asymmetric Laplace reference distribution. This formulation yields an explicit expression for the conditional quantile function, while allowing covariates to influence different features of the response distribution through distinct transformation components. The resulting framework encompasses several commonly used quantile regression specifications as special cases, including conventional linear quantile regression, heteroscedastic quantile models and models based on monotone transformations of the response.

For model estimation and covariate selection, we develop a maximum working-likelihood procedure based on the asymmetric Laplace reference distribution, together with a flow-adaptive Lasso penalty that facilitates covariate selection across different transformation components. We establish consistency, selection consistency and asymptotic normality under suitable regularity conditions. The finite-sample performance of the proposed methodology is investigated through simulation studies, focusing on quantile estimation and variable selection. Its practical utility is further illustrated through an application to infant growth data from the STARR study. The results demonstrate the potential of QRC as a unified and flexible framework for conditional quantile modelling, while facilitating the identification of covariates associated with different features of the conditional response distribution.
\end{abstract}


\section{Introduction}

Many statistical applications require more than a description of the conditional mean. In studies of growth, environmental risk, income, and treatment-effect heterogeneity, covariates can affect the lower tail, centre, or upper tail of the response distribution differently. Quantile regression directly models
\[
 Q_Y(\tau\mid x)=\inf\{q:\Pr(Y\leq q\mid x)\geq\tau\},
\]
and identifies the target conditional quantile through the check loss
\(\rho_\tau(u)=u\{\tau-\ind(u<0)\}\), where \(0<\tau<1\) \citep{koenker1978}. It therefore offers a detailed account of distributional heterogeneity. Recent work has extended quantile regression to massive data, streaming data, non-crossing curves, nonlinear mixed-effects models, simultaneous quantiles, and calibrated standard errors \citep{jiang2024massive,jiang2024streaming,jiang2023nocrossing,yu2023,hachem2024,ji2025}. These developments underscore the need to accommodate heteroscedasticity, nonlinear response scales, and distinct forms of covariate effects.

Regression by composition (RBC) of \citet{farewell2026} constructs a conditional distribution by applying successive covariate-indexed flows to a reference distribution. Their Gaussian example in Section~1.1 scales and translates a standard normal reference. With location \(m(x)\) and scale \(s(x)>0\), the implied \(\tau\)-quantile is \(m(x)+s(x)\Phi^{-1}(\tau)\), where \(\Phi\) is the standard normal distribution function. Both flows enter this quantile at levels other than the median.

\citet{cheng2026} proposed using the asymmetric Laplace distribution (ALD) as the RBC reference to connect the construction with the check loss. We develop this proposal into quantile regression by composition (QRC). The \(\tau\)-quantile of \(\ald_\tau(0,1)\) is zero, so the same scale and translation flows give \(m(x)\) a direct interpretation as the target quantile for any positive \(s(x)\). With a fixed common scale, maximizing the ALD working likelihood over the location parameters is equivalent to minimizing empirical check loss \citep{yu2001}.

We derive the working likelihood for monotone composite transformations and obtain the fitted quantile from the composite map. This formulation covers linear, heteroscedastic, and transformed-response quantile models. We develop a flow-adaptive lasso \citep{tibshirani1996,zou2006,fan2001,kadhem2026} to select covariates for individual flows and establish its large-sample properties.

The remainder of the paper is organized as follows. Section 2 presents QRC, its working likelihood, variable selection, and computation. Section 3 reports simulation results and an analysis of STARR infant height data. Section 4 concludes. Proofs are provided in the Appendix.

\section{Methodology}
\subsection{Construction of QRC models}

Under the general representation of \citet{farewell2026}, let \(\Pcal\) be a family of probability distributions on the sample space \(\mathcal{Y}\). The framework begins with a reference distribution \(p_0\in\Pcal\) and vector spaces \(V_1,\ldots,V_K\). Each \(V_k\) is equipped with a group action on \(\Pcal\), denoted by \(p\cdot v\), satisfying \(p\cdot0=p\) and \((p\cdot v)\cdot v'=p\cdot(v+v')\). Such a group action is called a \emph{flow}.

Let \(x_i\) denote the candidate covariate vector for observation \(i\), and let \(\beta_k\) denote the parameters of flow \(k\). Write \(\theta=(\beta_1^\top,\ldots,\beta_K^\top)^\top\in\Theta\) for the stacked parameter vector. The action index for flow \(k\) is \(\eta_{ki}=a_k(x_i;\beta_k)\). The function \(a_k\) is specified in advance and only needs to map into \(V_k\). It may be linear, spline-based, piecewise, or another interpretable parameterization. The flexibility of the conditional distribution derives from the choice of indices, the individual flows, and their composition. The conditional distribution is
\begin{equation}
 P_i=(((p_0\cdot\eta_{1i})\cdot\eta_{2i})\cdots)\cdot\eta_{Ki}.
 \label{eq:rbc}
\end{equation}
Equation \eqref{eq:rbc} constructs the conditional distribution before specifying a residual density. Different parameter functions control different distributional transformations rather than entering one conditional-mean model.

To obtain a quantile target, we take the reference distribution to be the ALD. Its density with location \(\mu\) and scale \(\sigma>0\) is
\begin{equation}
 f_\tau(y\mid\mu,\sigma)=\frac{\tau(1-\tau)}{\sigma}
 \exp\left\{-\rho_\tau\left(\frac{y-\mu}{\sigma}\right)\right\}.
 \label{eq:ald}
\end{equation}
For independent observations, the log working likelihood, up to an additive constant, is
\begin{equation}
 \ell(\beta_\tau,\sigma)=-\sum_{i=1}^n\left[\log\sigma+
 \sigma^{-1}\rho_\tau\{y_i-m(x_i;\beta_\tau)\}\right],
 \label{eq:ald-loglik}
\end{equation}
where \(m(\cdot;\beta_\tau)\) is a prespecified parametric function. If \(\sigma\) is fixed, maximizing \eqref{eq:ald-loglik} over \(\beta_\tau\) is equivalent to minimizing \(\sum_i\rho_\tau\{y_i-m(x_i;\beta_\tau)\}\). This is why the ALD can be used as a working likelihood for quantile regression \citep{yu2001}.

\begin{proposition}[Equivalence to the check-loss estimator]
Consider the compositional model \(Y_i\mid x_i\sim\ald_\tau(0,1)\cdot\sigma\cdot m(x_i;\beta_\tau)\). If \(\sigma>0\) is fixed, the maximum working-likelihood estimator of \(\beta_\tau\) equals the classical nonlinear quantile-regression estimator.
\end{proposition}

The ALD is not assumed to be the true data-generating distribution. It is a working distribution that locates a conditional quantile. Placing the ALD in the reference position of RBC embeds the quantile objective associated with the check loss into a compositional distributional construction. QRC is therefore a unified framework rather than a single model. It encompasses linear quantile regression, heteroscedastic quantile regression, log-quantile models for positive responses, and more complex growth-curve models. It also separates location, scale, and shape effects, which clarifies the distinct pathways through which covariates affect a conditional distribution.

\paragraph{Basic location-scale specification.}
In a general location-scale specification, location and scale flows are controlled by two parameter functions:
\[
 \texttt{model } y=\ald(0,1,\tau)\mid\texttt{Scale}\{s(x;\gamma_\tau)\}
 \mid\texttt{Translate}\{m(x;\beta_\tau)\}.
\]
The location component is governed by \(\beta_\tau\), and the scale component is governed by \(\gamma_\tau\). A homoscedastic model may restrict \(\gamma_\tau\) to an intercept, whereas a heteroscedastic model allows selected covariates to alter the local dispersion of the ALD working likelihood. Thus,
\begin{equation}
 Y_i\mid x_i,\beta_\tau,\gamma_\tau\sim
 \ald_\tau\{m(x_i;\beta_\tau),s(x_i;\gamma_\tau)\}.
 \label{eq:qrc-basic}
\end{equation}
Equivalently, if \(Z_i\sim\ald_\tau(0,1)\), then
\[Y_i=m(x_i;\beta_\tau)+s(x_i;\gamma_\tau)Z_i.\]
Because \(s(x_i;\gamma_\tau)>0\) and \(Q_Z(\tau)=0\),
\[Q_Y(\tau\mid x_i)=m(x_i;\beta_\tau).\]

\paragraph{Monotone transformation flows.}
Let \(h:\mathcal{Y}\to\R\) be strictly increasing. The transformation acts only on the response scale. Covariate effects remain represented by \(m(x_i;\beta_\tau)\) and \(s(x_i;\gamma_\tau)\), and the transformed QRC model is
\[h(Y_i)\sim\ald_\tau\{m(x_i;\beta_\tau),s(x_i;\gamma_\tau)\}.\]
This optional module places the working likelihood on a more suitable response scale. It does not introduce a second source of covariate nonlinearity. If the original scale is appropriate, \(h(y)=y\) reduces the model to \eqref{eq:qrc-basic}. Strict monotonicity gives
\[Q_Y(\tau\mid x_i)=h^{-1}\{m(x_i;\beta_\tau)\}.\]
The log transformation is a common example. For positive responses such as height, weight, or income, it prevents negative quantile predictions. The Box--Cox family generalizes the log transformation \citep{box1964}:
\[
 h(y)=\begin{cases}(y^\lambda-1)/\lambda,&\lambda\ne0,\\
 \log y,&\lambda=0.\end{cases}
\]
The parameter \(\lambda\) compresses or stretches the response scale, and can reduce skewness, stabilize dispersion, or simplify quantile curves on the transformed scale.

\paragraph{Quantiles under composite transformations.}
Equation \eqref{eq:rbc} maps a reference distribution to a conditional distribution through invertible transformations. Fix \(\tau\) and let \(U\sim\ald_\tau(0,1)\), with distribution and density functions \(F_0\) and \(f_0\). For observation \(i\), suppose flow \(k\) induces the transformation \(\psi_{ki}\{\cdot;a_k(x_i;\beta_k)\}\). The complete transformation is
\[
 T_i(\cdot;\theta)=\psi_{Ki}\{\cdot;a_K(x_i;\beta_K)\}\circ\cdots\circ
 \psi_{1i}\{\cdot;a_1(x_i;\beta_1)\}.
\]
Hence, \(Y_i\mid x_i,\theta\sim T_i(U;\theta)\). If each \(\psi_{ki}\) is differentiable, invertible, and strictly increasing, then so is \(T_i\). For any \(y_i\),
\[
 \begin{aligned}
 F_i(y_i\mid x_i,\theta)&=\Pr\{T_i(U;\theta)\le y_i\}\\
 &=F_0\{T_i^{-1}(y_i;\theta)\}.
 \end{aligned}
\]
Differentiation gives the conditional density
\begin{equation}
 f(y_i\mid x_i,\theta)=f_0\{T_i^{-1}(y_i;\theta)\}
 \left|\frac{\partial T_i^{-1}(y_i;\theta)}{\partial y_i}\right|.
 \label{eq:qrc-likelihood}
\end{equation}
Because the \(\tau\)-th quantile of \(\ald_\tau(0,1)\) is zero,
\[Q_Y(\tau\mid x_i)=T_i(0;\theta).\]
Thus, QRC directly represents the conditional quantile through the composite transformation.

The ALD remains a working distribution, rather than a required true error distribution. Based on \eqref{eq:qrc-likelihood}, define the average negative log working likelihood by
\begin{equation}
 L_n(\theta)=-\frac1n\sum_{i=1}^n\log f(y_i\mid x_i,\theta),
 \label{eq:qrc-negloglik}
\end{equation}
and define the maximum working-likelihood estimator as
\begin{equation}
 \bar\theta=\argmin_{\theta\in\Theta}L_n(\theta).
 \label{eq:qrc-mle}
\end{equation}

\subsection{Parameter estimation and variable selection}

The QRC model and its ALD working likelihood allow the contribution of each flow to be estimated. They also permit selection of covariates for individual flows. In a multi-flow model, a covariate can affect location, scale, or a response-scale transformation. An ordinary lasso does not distinguish this flow-specific block structure. We therefore use the flow-adaptive lasso estimator
\begin{equation}
 \widehat\theta=\argmin_{\theta\in\Theta}\left\{-\frac1n\sum_{i=1}^n\log f(y_i\mid x_i,\theta)
 +\sum_{k=1}^K\lambda_{n,k}\sum_{j=1}^{p_k}w_{kj}|\theta_{kj}|\right\}.
 \label{eq:flow-adaptive-lasso}
\end{equation}
Here \(\theta_{kj}\) is the \(j\)-th component of the parameter block for flow \(k\), \(\lambda_{n,k}\) is the penalty level, and \(w_{kj}\) is an adaptive weight. We use the unpenalized estimator \(\bar\theta\) as an initial estimator and take
$w_{kj}=(|\bar\theta_{kj}|+\varepsilon_n)^{-\gamma}$, $\gamma>0$, $\varepsilon_n=o(n^{-1/2}).$
The penalty levels may be selected by cross-validation. A common penalty grid can be used for all flows, or separate grids can reflect parameter-block sizes and modelling priorities.

\begin{assumption}[Local regularity]
The parameter space \(\Theta\) is closed, and \(\theta_0\) is the unique interior minimizer of \(L(\theta)=\E\{L_n(\theta)\}\). Let \(r_i(\theta)=T_i^{-1}(Y_i;\theta)\) and \(b_i(\theta)=\log|\partial T_i^{-1}(Y_i;\theta)/\partial Y_i|\). In a neighbourhood of \(\theta_0\), both functions have first and second derivatives with integrable envelopes. The conditional density of \(r_i(\theta_0)\) exists, is continuous, and is bounded near zero. Let
\[\psi_i=\{\tau-\ind(r_i(\theta_0)<0)\}\dot r_i(\theta_0)-\dot b_i(\theta_0).\]
Assume \(\E(\psi_i)=0\), \(\E\|\psi_i\|_2^2<\infty\), and a quadratic expansion of \(L(\theta)\) around \(\theta_0\) with positive-definite curvature matrix \(H(\theta_0)\).
\end{assumption}

The active set is \(S=\{(k,j):\theta_{0,kj}\ne0\}\), with complement
\(S^c=\{(k,j):\theta_{0,kj}=0\}\).

\begin{theorem}[Consistency]
Under Assumption 1, let \(\lambda_n=\max_k\lambda_{n,k}\to0\). If \(\max_{(k,j)\in S}w_{kj}=O_p(1)\), then a local minimizer of \eqref{eq:flow-adaptive-lasso} satisfies
\[\|\widehat\theta-\theta_0\|_2=O_p(n^{-1/2}+\lambda_n).\]
\end{theorem}

Consistency alone does not ensure that irrelevant parameters are estimated as zero. The following adaptive-lasso conditions establish selection consistency.

\begin{assumption}[Adaptive-lasso conditions]
For the adaptive weights defined in \eqref{eq:flow-adaptive-lasso}, suppose \(\lambda_{n,k}\asymp\lambda_n\), \(\sqrt n\lambda_n\to0\), and \(n^{(1+\gamma)/2}\lambda_n\to\infty\).
\end{assumption}

\begin{theorem}[Oracle property]
Under Assumptions 1 and 2, let \(\widehat\theta\) be the adaptive-lasso estimator in \eqref{eq:flow-adaptive-lasso}. Then
\[\Pr(\widehat\theta_{S^c}=0)\to1.\]
Moreover,
\[\sqrt n(\widehat\theta_S-\theta_{0,S})\xrightarrow{d}
 \normal\{0,H_{SS}^{-1}G_{SS}H_{SS}^{-1}\},\]
where \(G(\theta_0)=\Var(\psi_i)\), and \(H_{SS}\) and \(G_{SS}\) are the corresponding active-set submatrices.
\end{theorem}

The unpenalized QRC estimator and flow-adaptive lasso selection are summarized below.

\begin{center}
\begin{minipage}{0.94\textwidth}
\hrule\vspace{0.4em}
\noindent\textbf{Algorithm 1: Maximum working-likelihood and penalized estimation for QRC}
\vspace{0.4em}

\noindent\textbf{Input:} observations \(\{(y_i,x_i),i=1,\ldots,n\}\); quantile level \(\tau\); flow indices \(\eta_{ki}=a_k(x_i;\beta_k)\) and induced transformations \(\psi_{ki}\); composite transformation \(T_i(\cdot;\theta)\); and adaptive-weight constants \(\gamma\) and \(\varepsilon_n\).
\begin{enumerate}
 \item Set the reference distribution to \(p_\tau=\ald_\tau(0,1)\). Specify the flow actions in \eqref{eq:rbc} and their observation-scale transformations \(\psi_{ki}\), then construct \(T_i(\cdot;\theta)\).
 \item Obtain \(\bar\theta=\argmin_{\theta\in\Theta}L_n(\theta)\), and calculate \(w_{kj}=(|\bar\theta_{kj}|+\varepsilon_n)^{-\gamma}\).
 \item Solve \eqref{eq:flow-adaptive-lasso} for each candidate \(\lambda\). Select \(\widehat\lambda\) by QBIC or cross-validation and set \(\widehat\theta=\widehat\theta_{\widehat\lambda}\).
 \item Set \(\widehat S=\{(k,j):|\widehat\theta_{kj}|>c_0\}\). To reduce finite-sample shrinkage bias, optionally minimize \(L_n(\theta)\) again with \(\widehat S^c\) fixed at zero.
\end{enumerate}
\noindent\textbf{Output:} \(\widehat\theta\) and \(\widehat Q_Y(\tau\mid x_i)=T_i(0;\widehat\theta)\).\vspace{0.4em}
\hrule
\end{minipage}
\end{center}

\section{Simulation and empirical study}
In this section, we first employ a Monte Carlo simulation study to evaluate the finite-sample performance of the proposed procedures. Subsequently, we illustrate the application of the proposed methods through a real-data application. All simulations were conducted using Python.
\subsection{Simulation study}

We consider two data-generating mechanisms. Let \(Z_i\sim\ald_\tau(0,1)\). Their flow forms and observation-scale representations are
\[
\begin{array}{ll}
\text{Model 1:}&\begin{aligned}[t]
\texttt{model }y&=\ald(0,1,\tau)\mid\texttt{Scale}\{s_i\}\mid\texttt{Translate}\{m_i\},\\
&\Longleftrightarrow Y_i=m_i+\exp(s_i)Z_i;\end{aligned}\\[0.8em]
\text{Model 2:}&\begin{aligned}[t]
\texttt{model }y&=\ald(0,1,\tau)\mid\texttt{Scale}\{s_i\}\mid\texttt{Translate}\{m_i\}\mid\texttt{Exp},\\
&\Longleftrightarrow Y_i=\exp\{m_i+\exp(s_i)Z_i\}.\end{aligned}
\end{array}
\]
Here \(\texttt{Scale}\{s_i\}\) denotes \(u\mapsto\exp(s_i)u\), \(\texttt{Translate}\{m_i\}\) denotes \(u\mapsto u+m_i\), and \(\texttt{Exp}\) denotes \(u\mapsto\exp(u)\). Model 1 combines a translation flow and a scale flow. Model 2 adds an exponential flow for a positive response. Their true target quantiles are \(m_i\) and \(\exp(m_i)\), respectively.

We set \(\tau\in\{0.25,0.50,0.75\}\), \(n=400\), and \(p=50\). The covariate vector has a zero-mean multivariate normal distribution with \(\Sigma_{jk}=0.5^{|j-k|}\). The true location- and scale-flow coefficients are
$\beta=(0.8,0.6,0.5,0,\ldots,0)^\top$,
$\gamma=(0.35,0.35,0,\ldots,0)^\top.$
Specifically, \(m_i=x_i^\top\beta\) is the location linear predictor, and \(s_i=x_i^\top\gamma\) is the log-scale linear predictor.

Tables \ref{tab:sim-adaptive-parameter-ls} and \ref{tab:sim-adaptive-parameter-log} report means and standard deviations of the nonzero-parameter estimates from the Lasso QRC (LQRC). For the true-zero set \(S^c\), define
\[\operatorname{ZE}=\left\{|S^c|^{-1}\sum_{(k,j)\in S^c}\widehat\theta_{kj}^2\right\}^{1/2}.\]
A value closer to zero means that true-zero parameters are more strongly shrunk towards zero. Table \ref{tab:sim-adaptive-ze} reports ZE. The estimated means are generally close to the truth, and ZE remains small, supporting the accuracy of LQRC estimation.

\begin{table}[htbp]
\tbl{LQRC estimates of nonzero parameters in Model 1: mean (standard deviation).}
{\begin{tabular}{l|ccccc}\toprule
\(\tau\)&\(\widehat\beta_1\) (0.8)&\(\widehat\beta_2\) (0.6)&\(\widehat\beta_3\) (0.5)&\(\widehat\gamma_1\) (0.35)&\(\widehat\gamma_2\) (0.35)\\\midrule
0.25&0.800 (0.131)&0.578 (0.169)&0.451 (0.174)&0.373 (0.061)&0.370 (0.067)\\
0.50&0.814 (0.109)&0.600 (0.133)&0.458 (0.128)&0.369 (0.066)&0.372 (0.074)\\
0.75&0.811 (0.120)&0.598 (0.133)&0.512 (0.160)&0.368 (0.062)&0.369 (0.069)\\\bottomrule
\end{tabular}}\label{tab:sim-adaptive-parameter-ls}
\end{table}

\begin{table}[htbp]
\tbl{LQRC estimates of nonzero parameters in Model 2: mean (standard deviation).}
{\begin{tabular}{l|ccccc}\toprule
\(\tau\)&\(\widehat\beta_1\) (0.8)&\(\widehat\beta_2\) (0.6)&\(\widehat\beta_3\) (0.5)&\(\widehat\gamma_1\) (0.35)&\(\widehat\gamma_2\) (0.35)\\\midrule
0.25&0.773 (0.133)&0.622 (0.176)&0.404 (0.205)&0.317 (0.060)&0.327 (0.070)\\
0.50&0.790 (0.101)&0.621 (0.112)&0.473 (0.107)&0.352 (0.067)&0.365 (0.066)\\
0.75&0.819 (0.121)&0.610 (0.141)&0.476 (0.159)&0.337 (0.059)&0.330 (0.051)\\\bottomrule
\end{tabular}}\label{tab:sim-adaptive-parameter-log}
\end{table}

\begin{table}[htbp]
\tbl{Estimation error for the true-zero parameter set, ZE: mean (standard deviation).}
{\begin{tabular}{l|ccc}\toprule
Model&\(\tau=0.25\)&\(\tau=0.50\)&\(\tau=0.75\)\\\midrule
Model 1&0.049 (0.017)&0.042 (0.013)&0.043 (0.014)\\
Model 2&0.042 (0.017)&0.037 (0.013)&0.038 (0.014)\\\bottomrule
\end{tabular}}\label{tab:sim-adaptive-ze}
\end{table}

The competing methods are unpenalized QRC, linear quantile regression (QR), and, for positive-response Model 2, log-scale QR (Log-QR). LQRC uses \(\gamma=1\), \(\varepsilon_n=0.05\), and a QBIC-type criterion to select the penalty from \(\{0.0005,0.001,0.002,0.005,0.01\}\). Evaluation metrics include
\[
\operatorname{QRMSE}=\left[n^{-1}\sum_{i=1}^n\{\widehat Q_Y(\tau\mid x_i)-Q_Y(\tau\mid x_i)\}^2\right]^{1/2},
\]
the QRC parameter error \(\|\widehat\theta-\theta_0\|_2\), and the true- and false-positive rates (TPR and FPR) for LQRC. With \(\widehat S=\{(k,j):|\widehat\theta_{kj}|>0.05\}\),
$\operatorname{TPR}={|\widehat S\cap S|}/{|S|}$,
$\operatorname{FPR}={|\widehat S\cap S^c|}/{|S^c|}.$
Each entry below is the mean across 100 replicates, with its standard deviation in parentheses.

Tables \ref{tab:sim-qrmse-ls}--\ref{tab:sim-selection} show that LQRC reduces QRMSE and parameter error in both models. The flow-specific penalty removes irrelevant covariates and improves finite-sample performance. In Model 2, raw-scale QR ignores the positive response-scale structure, and Log-QR only uses a fixed log transformation. LQRC represents both location and scale flows and has lower QRMSE in this design. TPR exceeds 0.97 in every setting, while FPR is approximately 0.06--0.08. Thus, the proposed penalty retains true nonzero flow parameters and controls spurious inclusions.

\begin{table}[htbp]
\tbl{QRMSE for each method in Model 1: mean (standard deviation).}
{\begin{tabular}{c|ccc}\toprule
\(\tau\)&QRC&LQRC&QR\\\midrule
0.25&1.126 (0.184)&0.454 (0.153)&1.058 (0.151)\\
0.50&0.891 (0.128)&0.339 (0.124)&0.827 (0.112)\\
0.75&1.121 (0.149)&0.390 (0.128)&1.055 (0.143)\\\bottomrule
\end{tabular}}\label{tab:sim-qrmse-ls}
\end{table}

\begin{table}[htbp]
\tbl{QRMSE for each method in Model 2: mean (standard deviation).}
{\begin{tabular}{c|cccc}\toprule
\(\tau\)&QRC&LQRC&QR&Log-QR\\\midrule
0.25&22.366 (23.923)&3.385 (2.321)&29.808 (3.182)&26.803 (34.533)\\
0.50&14.767 (10.210)&3.211 (2.721)&24.721 (3.379)&14.380 (11.372)\\
0.75&32.431 (38.468)&3.542 (2.081)&23.340 (3.033)&18.812 (21.498)\\\bottomrule
\end{tabular}}\label{tab:sim-qrmse-log}
\end{table}

\begin{table}[htbp]
\tbl{QRC parameter estimation error: mean (standard deviation).}
{\begin{tabular}{lc|cc}\toprule
Model&\(\tau\)&QRC&LQRC\\\midrule
Model 1&0.25&1.765 (0.244)&0.571 (0.182)\\
Model 1&0.50&1.531 (0.177)&0.466 (0.156)\\
Model 1&0.75&1.749 (0.210)&0.497 (0.142)\\\hline
Model 2&0.25&1.741 (0.247)&0.513 (0.183)\\
Model 2&0.50&1.524 (0.199)&0.426 (0.133)\\
Model 2&0.75&1.710 (0.249)&0.458 (0.152)\\\bottomrule
\end{tabular}}\label{tab:sim-param-error}
\end{table}

\begin{table}[htbp]
\tbl{Variable-selection performance of LQRC: mean (standard deviation).}
{\begin{tabular}{lc|cc}\toprule
Model&\(\tau\)&TPR&FPR\\\midrule
Model 1&0.25&0.984 (0.055)&0.081 (0.031)\\
Model 1&0.50&0.994 (0.034)&0.076 (0.029)\\
Model 1&0.75&0.994 (0.034)&0.071 (0.029)\\\hline
Model 2&0.25&0.970 (0.072)&0.061 (0.025)\\
Model 2&0.50&0.996 (0.040)&0.066 (0.030)\\
Model 2&0.75&0.992 (0.039)&0.058 (0.029)\\\bottomrule
\end{tabular}}\label{tab:sim-selection}
\end{table}

\paragraph{ALD misspecification.}
For a fixed positive scale function in \eqref{eq:qrc-basic}, the population criterion for location is a weighted check loss. The true conditional quantile minimizes this criterion whenever it belongs to the location model. We examine this property for unpenalized QRC using
\[
Y=0.2+0.8X_1+0.6X_2-0.5X_3+0.6g(X)Z,\qquad
g(X)=\exp(0.6X_1+0.35X_2),
\]
where \(X_1,\ldots,X_5\) are independent uniform variables on \([-\sqrt{3},\sqrt{3}]\). Independently of \(X\), we draw errors from \(\ald_\tau(0,1)\), the standard normal, Student's \(t_3\), or the standard lognormal distribution. We subtract the population \(\tau\)-quantile and divide by the standard deviation to obtain \(Z\). The location term is consequently the true conditional \(\tau\)-quantile in all four settings.

QRC and Gaussian RBC share the location basis \(1,X_1,\ldots,X_5,g(X)\) and use \(1,X_1,\ldots,X_5\) for log-scale. The \(g(X)\) term lets the Gaussian model represent the true conditional mean under Gaussian errors. Ordinary QR uses the same location basis. The check losses in QRC and QR are smoothed with bandwidth \(1/n\). Each fit is evaluated using 20\,000 independently drawn test covariates.

\begin{table}[htbp]
\tbl{Mean test QRMSE under each error law, averaged over \(\tau=0.25,0.50,0.75\) and 500 replicates per setting.}
{\begin{tabular}{@{}lrrrrrr@{}}\toprule
&\multicolumn{3}{c}{\(n=400\)}&\multicolumn{3}{c}{\(n=1600\)}\\
\cmidrule(lr){2-4}\cmidrule(l){5-7}
Error law & QRC & QR & Gaussian RBC & QRC & QR & Gaussian RBC\\\midrule
ALD & 0.058 & 0.066 & 0.097 & 0.028 & 0.031 & 0.055\\
Normal & 0.116 & 0.131 & 0.099 & 0.057 & 0.066 & 0.049\\
\(t_3\) & 0.080 & 0.089 & 0.179 & 0.039 & 0.044 & 0.158\\
Lognormal & 0.062 & 0.069 & 0.309 & 0.032 & 0.036 & 0.303\\
\bottomrule
\end{tabular}}\label{tab:ald-misspecification}
\end{table}

Table~\ref{tab:ald-misspecification} shows that QRC's QRMSE decreases as \(n\) increases at every quantile level under each non-ALD error law. QRC yields lower QRMSE than the Gaussian RBC fit under \(t_3\) and lognormal errors. Gaussian RBC yields the lowest QRMSE under normal errors. The experiment supports the robustness of QRC point quantile estimates to the error-shape misspecification considered in this location--scale design.

\subsection{STARR infant height data}

We illustrate QRC using the STARR infant growth data publicly provided in the \texttt{rbc} R package. STARR is a clinical-data resource in the Stanford Medicine Research Data Repository \citep{weber2024}. The public \texttt{rbc::starr} analysis data include de-identified child identifiers, sex, age, height, and weight. The original records contain 14,695 children observed for up to three years after birth. We use the subset of 11,655 children with at least one height measurement. After excluding missing height, nonpositive height, and ages outside the first three years, the analysis contains 105,071 height observations. They comprise 5,676 girls with 51,158 observations and 5,979 boys with 53,913 observations.

Infant height \(Y\) is a positive continuous response. Its conditional distribution shows nonlinear growth and heteroscedasticity with age. Let \(d_i\) be age in days, \(a_i=d_i/365.25\), \(g_i\) be the indicator for boys, and \(r_i=(280+d_i)^{-1}\). At fixed \(\tau\), we use the composite flow
\[
Y_i=\texttt{Exp}\circ\texttt{Translate}\{m_\tau(a_i,r_i,g_i)\}
\circ\texttt{Scale}(\sigma_\tau)(Z_i),\qquad Z_i\sim\ald_\tau(0,1),
\]
or, equivalently,
\[Y_i=\exp\{m_\tau(a_i,r_i,g_i)+\sigma_\tau Z_i\},\qquad Z_i\sim\ald_\tau(0,1),\]
where \(\sigma_\tau>0\) is the ALD working-scale parameter. The location-flow predictor is
\[
\begin{aligned}
m_\tau(a_i,r_i,g_i)={}&\beta_{0\tau}+\beta_{1\tau}\tilde a_i+
\beta_{2\tau}\tilde a_i^2+\beta_{3\tau}\tilde r_i+\beta_{4\tau}g_i\\
&+\beta_{5\tau}g_i\tilde a_i+\beta_{6\tau}g_i\tilde a_i^2+
\beta_{7\tau}g_i\tilde r_i,
\end{aligned}
\]
where \(\tilde a_i\) and \(\tilde r_i\) are standardized age and inverse-age terms.

The specification reflects rapid early growth followed by gradual deceleration. A similar growth pattern was modelled in the RBC analysis of STARR data by \citet{farewell2026}. The inverse-age term captures high curvature after birth, while the quadratic age term captures smooth growth over the first three years. The linear age term, the sex main effect, and their interactions are candidate variables selected by the adaptive lasso. We first obtain an unpenalized fit on the log-height scale, construct weights \(w_j=(|\bar\beta_j|+0.01)^{-1}\), and select the penalty from \(\{1,3,10,30,100,300,1000,3000\}\) using a QBIC-type criterion. We use the selection threshold \(0.003\), refit on the selected support, and map fitted quantiles back to the original height scale through the exponential flow.

Table \ref{tab:starr-qrc-coef} gives post-lasso estimates at three representative quantiles. A zero means that the candidate term was not selected for the location flow. All coefficients act on log height, and can be interpreted approximately as proportional changes in height quantiles. At all three levels, the adaptive lasso retains the inverse-age term, the quadratic age term, and the boy main effect. It shrinks the linear age term and all sex interactions to zero. The inverse-age coefficient is negative. Since the standardized \((280+d_i)^{-1}\) term is large shortly after birth and declines rapidly, its contribution to \(m_\tau\) rises quickly early in life and then levels off. The positive quadratic coefficient adds a smoothly curved age trend. The positive boy effect shifts height quantiles upward for boys. The zero interaction terms indicate that, under this candidate model and penalty, sex primarily changes the overall level rather than the shape of the growth curve.

\begin{table}[htbp]
\tbl{Post-lasso estimates for the QRC-adaptive-lasso location flow in the STARR height data.}
{\begin{tabular}{lccc}\toprule
Term&\(\tau=0.10\)&\(\tau=0.50\)&\(\tau=0.90\)\\\midrule
Intercept&4.143&4.198&4.248\\
\(\tilde a\)&0&0&0\\
\(\tilde a^2\)&0.005&0.007&0.008\\
\(\tilde r\)&-0.183&-0.178&-0.176\\
Boy&0.020&0.020&0.020\\
Boy \(\times\tilde a\)&0&0&0\\
Boy \(\times\tilde a^2\)&0&0&0\\
Boy \(\times\tilde r\)&0&0&0\\\bottomrule
\end{tabular}}\label{tab:starr-qrc-coef}
\end{table}

\begin{figure}[htbp]\centering
\includegraphics[width=0.92\textwidth]{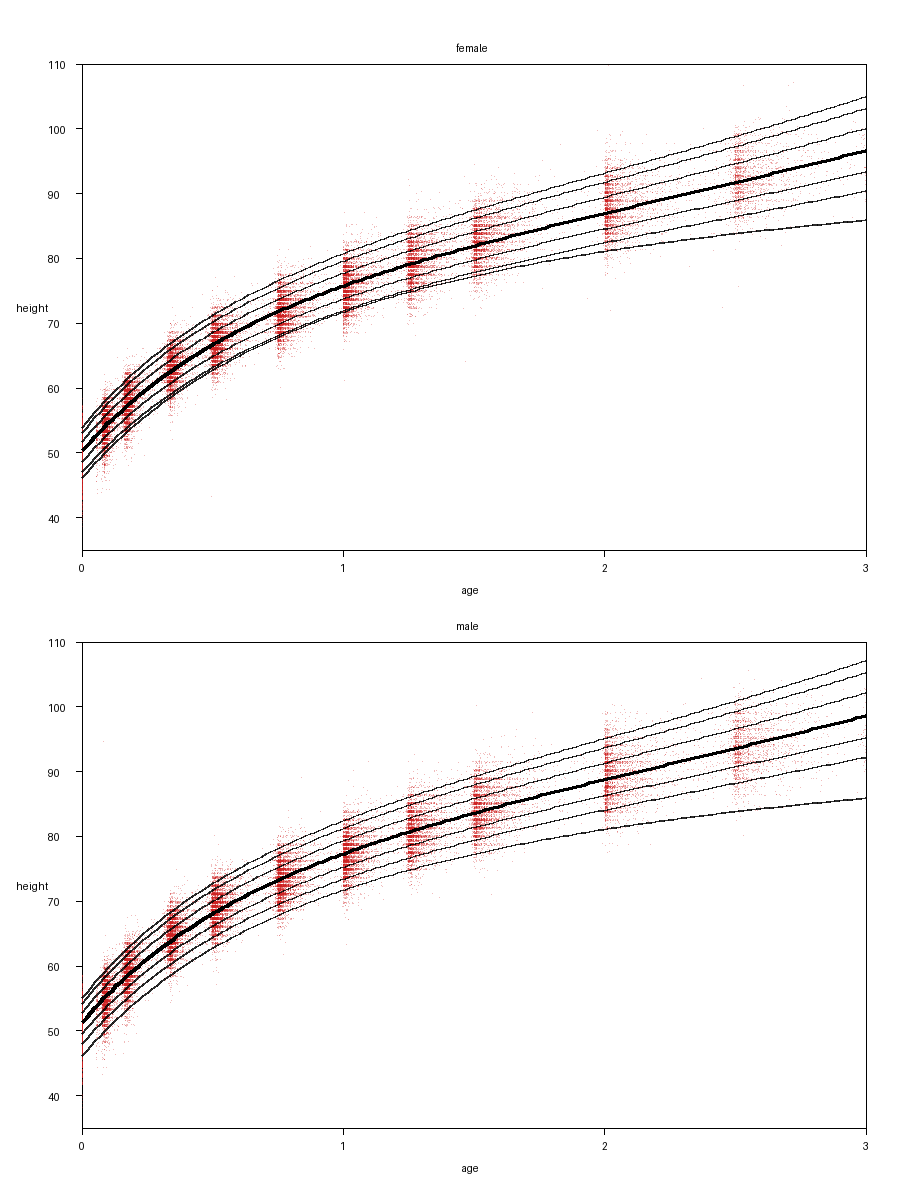}
\caption{LQRC reference quantile curves for STARR infant height data. Red points are height observations during the first three years. Black curves are estimated conditional quantiles at \(\tau=0.05,0.10,0.25,0.50,0.75,0.90,0.95\); the median curve is shown in a heavier line.}
\label{fig:starr-height-qrc}
\end{figure}

We fit seven quantiles, \(\tau=0.05,0.10,0.25,0.50,0.75,0.90,0.95\), and plot sex-specific reference curves. Figure \ref{fig:starr-height-qrc} shows that LQRC captures the nonlinear growth pattern, with rapid gains after birth and slower gains later. Table \ref{tab:starr-qrc-coef} indicates that the inverse-age and quadratic-age terms generate this shape. The curves for boys lie slightly above those for girls, consistently with the selected boy main effect. Their zero interactions indicate a predominantly level-based sex difference. The distance between low and high quantiles increases with age, which reflects increasing dispersion of height.

\section{Conclusion}

We proposed QRC, which combines the distributional-transformation principle of RBC with an ALD working likelihood. The framework constructs conditional models with an explicit quantile interpretation at the distributional level. It represents location, scale, and response-scale effects as covariate-driven flows, and obtains the target conditional quantile directly from the final composite transformation. Classical, heteroscedastic, and monotone-transformation quantile models are all contained in this formulation.

For estimation, we developed maximum working likelihood and a flow-adaptive lasso for variable selection in multi-flow models. Under local regularity and appropriate penalty conditions, the estimator is consistent, selection-consistent, and asymptotically normal on the active set. Simulations show improved quantile accuracy and sparsity in the presence of irrelevant covariates. The STARR application demonstrates interpretable conditional quantile curves for a positive, heteroscedastic growth outcome.

Several extensions remain. In light of the discussion by \citet{cheng2026}, QRC can be extended from single-quantile fitting to joint modelling across quantile levels. Such an approach could address quantile crossing, the role of scale flows in quantile interpretation, and information sharing across quantiles. Adaptive updating methods for streaming data are another important direction.

\section*{Acknowledgements}
This research was supported by the Humanities and Social Sciences Research Planning Fund of the Ministry of Education (Grant No. 25YJA910003); the National Social Science Fund of China (Grant No. 25BTJ041); the National Key R\&D Program of China (Grant No. 2024YFA1013502); the National Natural Science Foundation of China (Grant Nos. U23A2064 and 12531013); the Natural Science Foundation of Zhejiang Province (Grant No. LY24A010004); and the Chern Institute of Mathematics Visiting Scholar Program.

\appendix
\section{Proofs}

\paragraph{Proof of Proposition 1.}
\begin{proof}
The compositional model \(Y_i\mid x_i\sim\ald_\tau(0,1)\cdot\sigma\cdot m(x_i;\beta_\tau)\) first draws from a reference distribution with \(\tau\)-th quantile zero, then applies the common scale action \(\sigma\) and translation \(m(x_i;\beta_\tau)\). Thus, if \(Z_i\sim\ald_\tau(0,1)\), then \(Y_i=\sigma Z_i+m(x_i;\beta_\tau)\). Let \(\mu_i=m(x_i;\beta_\tau)\). Since \(\sigma>0\), the transformation is one-to-one and \(Z_i=(Y_i-\mu_i)/\sigma\). The reference density is \(f_Z(z)=\tau(1-\tau)\exp\{-\rho_\tau(z)\}\). The one-dimensional change-of-variables formula gives
\[
 f_Y(y_i\mid x_i,\beta_\tau,\sigma)=\frac{\tau(1-\tau)}{\sigma}
 \exp\left[-\rho_\tau\left\{\frac{y_i-m(x_i;\beta_\tau)}{\sigma}\right\}\right].
\]
For independent observations, the log working likelihood is
\[
 \ell(\beta_\tau)=n\log\{\tau(1-\tau)\}-n\log\sigma-
 \sum_{i=1}^n\rho_\tau\left\{\frac{y_i-m(x_i;\beta_\tau)}{\sigma}\right\}.
\]
Both \(\tau\) and \(\sigma\) are fixed. The first two terms do not depend on \(\beta_\tau\). Moreover, positive homogeneity of the check loss gives \(\rho_\tau(cu)=c\rho_\tau(u)\) for \(c>0\). Hence,
\[
\sum_{i=1}^n\rho_\tau\left\{\frac{y_i-m(x_i;\beta_\tau)}{\sigma}\right\}
=\frac1\sigma\sum_{i=1}^n\rho_\tau\{y_i-m(x_i;\beta_\tau)\}.
\]
This objective differs from the classical nonlinear quantile-regression objective only by a positive constant. The two objectives therefore have the same minimizer.
\end{proof}

\paragraph{Proof of Theorem 1.}
\begin{proof}
Let \(Q_n(\theta)=L_n(\theta)+P_n(\theta)\), where
\[P_n(\theta)=\sum_{k=1}^K\lambda_{n,k}\sum_{j=1}^{p_k}w_{kj}|\theta_{kj}|,\]
and let \(r_n=n^{-1/2}+\lambda_n\). It suffices to show that, for every \(\varepsilon>0\), there is a sufficiently large constant \(C\) such that
\[
\Pr\left[\inf_{\|u\|_2=C}\{Q_n(\theta_0+r_nu)-Q_n(\theta_0)\}>0\right]\ge1-\varepsilon.
\]
If this holds, the minimizer of \(Q_n\) over the closed ball of radius \(Cr_n\) around \(\theta_0\) lies in its interior. It is a local minimizer \(\widehat\theta\), and \(\|\widehat\theta-\theta_0\|_2\le Cr_n\).

By \eqref{eq:qrc-likelihood} and \eqref{eq:qrc-negloglik}, ignoring constants independent of \(\theta\),
\[L_n(\theta)=\frac1n\sum_{i=1}^n[\rho_\tau\{r_i(\theta)\}-b_i(\theta)].\]
Let \(h=r_nu\), \(\Delta_i=r_i(\theta_0+h)-r_i(\theta_0)\), and \(\|u\|_2=C\). Assumption 1 yields \(\Delta_i=\dot r_i(\theta_0)^\top h+O(\|h\|_2^2)\), and gives a second-order Taylor expansion for \(b_i\). Applying Knight's identity,
\[
\rho_\tau(v+t)-\rho_\tau(v)=t\{\tau-\ind(v<0)\}+
\int_0^t\{\ind(v\le s)-\ind(v\le0)\}\,\dd s,
\]
to \(v=r_i(\theta_0)\) and \(t=\Delta_i\), combines the linear terms into \(h^\top S_n\), where \(S_n=n^{-1}\sum_i\psi_i=O_p(n^{-1/2})\). The integral term, the second-order expansion of \(r_i\), and that of \(b_i\) yield the quadratic curvature term. Continuity and boundedness of the residual density and the integrable envelopes control the empirical remainder. Uniformly over \(\|u\|_2=C\),
\[
L_n(\theta_0+r_nu)-L_n(\theta_0)=r_nu^\top S_n+
\frac12r_n^2u^\top H(\theta_0)u+o_p(r_n^2).
\]
Positive definiteness of \(H(\theta_0)\) gives \(u^\top H(\theta_0)u\ge c\|u\|_2^2\) for some \(c>0\). Since \(n^{-1/2}\le r_n\), the likelihood difference is bounded below by
\[\frac12cr_n^2C^2-O_p(r_nn^{-1/2}C)+o_p(r_n^2).\]

For the penalty, \(|a|-|b|\ge-|a-b|\) and \(\theta_{0,kj}=0\) on \(S^c\) give
\[
P_n(\theta)-P_n(\theta_0)\ge-
\sum_{(k,j)\in S}\lambda_{n,k}w_{kj}|\theta_{kj}-\theta_{0,kj}|
=-O_p(\lambda_nr_nC).
\]
The last equality uses bounded active-set weights and fixed parameter dimension. Since \(\lambda_n\le r_n\), the negative penalty perturbation is \(O_p(Cr_n^2)\). Combining the two bounds gives
\[
Q_n(\theta_0+r_nu)-Q_n(\theta_0)\ge r_n^2\{\tfrac12cC^2-O_p(C)-o_p(1)\}.
\]
The positive term grows as \(C^2\), while stochastic and penalty terms grow no faster than \(C\). Choosing \(C\) sufficiently large proves the required sphere inequality and hence \(\|\widehat\theta-\theta_0\|_2=O_p(r_n)\).
\end{proof}

\paragraph{Proof of Theorem 2.}
\begin{proof}
The unpenalized estimator is the case \(\lambda_n=0\) in Theorem 1. Hence \(\|\bar\theta-\theta_0\|_2=O_p(n^{-1/2})\). For \((k,j)\in S\), \(\bar\theta_{kj}\to\theta_{0,kj}\ne0\), so \(w_{kj}=O_p(1)\). For \((k,j)\in S^c\), \(\bar\theta_{kj}=O_p(n^{-1/2})\). Since \(\varepsilon_n=o(n^{-1/2})\), for any small \(\delta>0\), with probability at least \(1-\delta\),
\[w_{kj}=(|\bar\theta_{kj}|+\varepsilon_n)^{-\gamma}\ge M^{-\gamma}n^{\gamma/2}\]
for some constant \(M>0\).

First consider the constrained submodel \(\theta_{S^c}=0\). Let \(\widehat\theta_S\) be its local minimizer. On the active set, the KKT condition is
\[
0=\dot L_{n,S}(\widehat\theta_S,0)+
\big(\lambda_{n,k}w_{kj}\operatorname{sgn}(\widehat\theta_{kj})\big)_{(k,j)\in S}.
\]
The local expansion used in Theorem 1 gives
\[\dot L_{n,S}(\widehat\theta_S,0)=S_{n,S}+
H_{SS}(\widehat\theta_S-\theta_{0,S})+o_p(n^{-1/2}).\]
The active penalty derivative is \(o_p(n^{-1/2})\), because \(w_{kj}=O_p(1)\), \(\lambda_{n,k}\asymp\lambda_n\), and \(\sqrt n\lambda_n\to0\). Thus,
\[\sqrt n(\widehat\theta_S-\theta_{0,S})=-H_{SS}^{-1}\sqrt nS_{n,S}+o_p(1).\]
The central limit theorem yields the stated asymptotic normality.

For an inactive coordinate, the KKT condition at \((\widehat\theta_S,0)\) is
\[|\dot L_{n,kj}(\widehat\theta_S,0)|\le\lambda_{n,k}w_{kj}.\]
The local subgradient expansion and \(\widehat\theta_S-\theta_{0,S}=O_p(n^{-1/2})\) imply that the left side is \(O_p(n^{-1/2})\). The right side has at least order \(\lambda_nn^{\gamma/2}\). The condition \(n^{(1+\gamma)/2}\lambda_n\to\infty\) makes the latter dominate the former. With fixed parameter dimension, this holds jointly for every coordinate in \(S^c\) with probability tending to one. The complete KKT conditions are therefore satisfied at \((\widehat\theta_S,0)\), which is a local minimizer. Hence \(\Pr(\widehat\theta_{S^c}=0)\to1\), completing the proof.
\end{proof}


\begin{thebibliography}{99}
\bibitem[Box and Cox(1964)]{box1964} Box, G. E. P. and Cox, D. R. (1964). An analysis of transformations. \emph{Journal of the Royal Statistical Society: Series B}, 26(2), 211--252.
\bibitem[Cheng et~al.(2026)]{cheng2026} Cheng, K., Jiang, R., Wang, J. and Yu, K. (2026). Cheng et al's contribution to the Discussion of `Regression by composition' by Farewell et al. \emph{Journal of the Royal Statistical Society Series B: Statistical Methodology}, qkag097. doi: \href{https://doi.org/10.1093/jrsssb/qkag097}{10.1093/jrsssb/qkag097}.
\bibitem[Farewell et~al.(2026)]{farewell2026} Farewell, D. M., Daniel, R. M., Stensrud, M. J. and Huitfeldt, A. (2026). Regression by composition. \emph{Journal of the Royal Statistical Society Series B: Statistical Methodology}, qkag112. doi: \href{https://doi.org/10.1093/jrsssb/qkag112}{10.1093/jrsssb/qkag112}.
\bibitem[Fan and Li(2001)]{fan2001} Fan, J. and Li, R. (2001). Variable selection via nonconcave penalized likelihood and its oracle properties. \emph{Journal of the American Statistical Association}, 96(456), 1348--1360. doi: \href{https://doi.org/10.1198/016214501753382273}{10.1198/016214501753382273}.
\bibitem[Hachem and Abboud(2024)]{hachem2024} Hachem, H. and Abboud, C. (2024). Bayesian estimation of simultaneous regression quantiles using Hamiltonian Monte Carlo. \emph{Algorithms}, 17(6), 224. doi: \href{https://doi.org/10.3390/a17060224}{10.3390/a17060224}.
\bibitem[Ji et~al.(2025)]{ji2025} Ji, F., Lee, J. and Rabe-Hesketh, S. (2025). Valid standard errors for Bayesian quantile regression with clustered and independent data. \emph{Journal of Educational and Behavioral Statistics}, OnlineFirst. doi: \href{https://doi.org/10.3102/10769986251379738}{10.3102/10769986251379738}.
\bibitem[Jiang et~al.(2024)]{jiang2024massive} Jiang, R., Chen, S. and Wang, F.-Y. (2024). Quantile regression for massive data set. \emph{Communications in Statistics - Simulation and Computation}, 53(12), 5875--5883. doi: \href{https://doi.org/10.1080/03610918.2023.2202840}{10.1080/03610918.2023.2202840}.
\bibitem[Jiang and Yu(2023)]{jiang2023nocrossing} Jiang, R. and Yu, K. (2023). No-crossing single-index quantile regression curve estimation. \emph{Journal of Business \& Economic Statistics}, 41(2), 309--320. doi: \href{https://doi.org/10.1080/07350015.2021.2013245}{10.1080/07350015.2021.2013245}.
\bibitem[Jiang and Yu(2024)]{jiang2024streaming} Jiang, R. and Yu, K. (2024). Unconditional quantile regression for streaming datasets. \emph{Journal of Business \& Economic Statistics}, 42(4), 1143--1154. doi: \href{https://doi.org/10.1080/07350015.2023.2293162}{10.1080/07350015.2023.2293162}.
\bibitem[Kadhem(2026)]{kadhem2026} Kadhem, S. K. (2026). Regularized regression by composition: Identifiability, structured penalization, and statistical guarantees for multi-flow distributional models. arXiv preprint arXiv:2603.25919.
\bibitem[Koenker and Bassett(1978)]{koenker1978} Koenker, R. and Bassett, G. (1978). Regression quantiles. \emph{Econometrica}, 46(1), 33--50.
\bibitem[Tibshirani(1996)]{tibshirani1996} Tibshirani, R. (1996). Regression shrinkage and selection via the lasso. \emph{Journal of the Royal Statistical Society: Series B}, 58(1), 267--288.
\bibitem[Weber et~al.(2024)]{weber2024} Weber, S. C., Pallas, J., Olson, G., Love, D., Malunjkar, S., Boosi, S., Loh, E., Datta, S. and Ferris, T. A. (2024). Compliant self service access to secondary use clinical data at Stanford Medicine. arXiv preprint arXiv:2412.04248.
\bibitem[Yu and Moyeed(2001)]{yu2001} Yu, K. and Moyeed, R. A. (2001). Bayesian quantile regression. \emph{Statistics and Probability Letters}, 54(4), 437--447. doi: \href{https://doi.org/10.1016/S0167-7152(01)00124-9}{10.1016/S0167-7152(01)00124-9}.
\bibitem[Yu and Yu(2023)]{yu2023} Yu, H. and Yu, L. (2023). Flexible Bayesian quantile regression for nonlinear mixed effects models based on the generalized asymmetric Laplace distribution. \emph{Journal of Statistical Computation and Simulation}, 93(15), 2725--2750. doi: \href{https://doi.org/10.1080/00949655.2023.2204437}{10.1080/00949655.2023.2204437}.
\bibitem[Zou(2006)]{zou2006} Zou, H. (2006). The adaptive lasso and its oracle properties. \emph{Journal of the American Statistical Association}, 101(476), 1418--1429. doi: \href{https://doi.org/10.1198/016214506000000735}{10.1198/016214506000000735}.
\end{thebibliography}
\end{document}